\documentclass[aps,prl,reprint,longbibliography,superscriptaddress,floatfix]{revtex4-2}
\usepackage[T1]{fontenc}
\usepackage{amsmath,amssymb,bm,graphicx,booktabs,float}
\usepackage{xcolor}
\definecolor{referenceblue}{RGB}{0,51,180}
\usepackage[colorlinks=true,citecolor=referenceblue,
 linkcolor=referenceblue,urlcolor=referenceblue]{hyperref}
\begin{document}
\title{Inverse Problem Approach for Parton Distribution Functions from Lattice Mellin Moments}
\author{Yong Zheng}
\affiliation{Frontiers Science Center for Rare Isotopes, and School of Nuclear Science and Technology, Lanzhou University, Lanzhou 730000, China}
\author{Sreeraj Nair}
\email[Corresponding author: ]{lzu\_sreeraj@lzu.edu.cn}
\affiliation{Frontiers Science Center for Rare Isotopes, and School of Nuclear Science and Technology, Lanzhou University, Lanzhou 730000, China}
\author{Ting Wei}
\affiliation{School of Mathematics and Statistics, Lanzhou University, Lanzhou 730000, China}
\author{Ao-Sheng Xiong}
\affiliation{Frontiers Science Center for Rare Isotopes, and School of Nuclear Science and Technology, Lanzhou University, Lanzhou 730000, China}
\author{Ji Xu}
\affiliation{Frontiers Science Center for Rare Isotopes, and School of Nuclear Science and Technology, Lanzhou University, Lanzhou 730000, China}
\author{Fu-Sheng Yu}
\affiliation{Frontiers Science Center for Rare Isotopes, and School of Nuclear Science and Technology, Lanzhou University, Lanzhou 730000, China}
\affiliation{Lanzhou Center for Theoretical Physics, Key Laboratory of Theoretical Physics of Gansu Province, Key Laboratory of Quantum Theory and Applications of MoE, Gansu Provincial Research Center for Basic Disciplines of Quantum Physics, Lanzhou University, Lanzhou 730000, China}
\begin{abstract}
Recovering parton distributions from a few lattice QCD Mellin moments is an
ill-posed inverse problem, and fitted forms mix differences between the data
with the choice of parametrization. We apply one Tikhonov inverse without a
global functional form to local and nonlocal pion and kaon moments and
gradient-flow pion moments. The regularization, more than the moment errors,
governs the uncertainty in \(x\). Within this uncertainty the pion
distributions from the three methods agree only in part, while the kaon's
antistrange quark carries its momentum at clearly larger \(x\) than the light
quark.
\end{abstract}
\maketitle

\emph{Introduction.---}
How much of the shape of a parton distribution function (PDF) can
lattice QCD determine from a few Mellin moments? For a valence PDF
\(q_v(x)\), the momentum fraction \(M_1=\langle x\rangle\) fixes the
area under \(xq_v(x)\), and higher moments give greater weight to
partons carrying a large fraction \(x\) of the hadron's longitudinal
momentum. Current lattice calculations provide between three and six
moments, with relative errors that grow with the order. Yet distributions with different peak positions can have
exactly the same first few moments. Recovering a function on
\([0,1]\) from finitely many moments is the truncated Hausdorff
moment problem \cite{Hausdorff1923,Talenti1987,Gerth2021}: any
reconstruction needs additional input, and the effect of that input
belongs in the quoted uncertainty.

This question is central to the study of pion and kaon structure.
The large-\(x\) behavior of the pion PDF remains under debate
\cite{JAM,FANTO,XFitter}. Experimental constraints come mainly from
pion-induced Drell--Yan data \cite{Conway1989} and are scarce for the kaon
\cite{Badier1980,JAMPionKaon2026}.
Lattice QCD \cite{Constantinou2021} provides momentum fractions at
physical quark masses \cite{AlexandrouMomentum}, higher moments from
local operators \cite{Alexandrou2021,Alexandrou} and from nonlocal
matrix elements \cite{Radyushkin2017,Joo2019,Gao2022,Miller}, and pion
moment ratios from gradient flow
\cite{Shindler2024,Gradient,GradientDetails}, while large-momentum
effective theory obtains the \(x\) dependence from spatial correlators
\cite{Ji2013,Lin}.

\begin{figure*}[t]
\includegraphics[width=\textwidth]{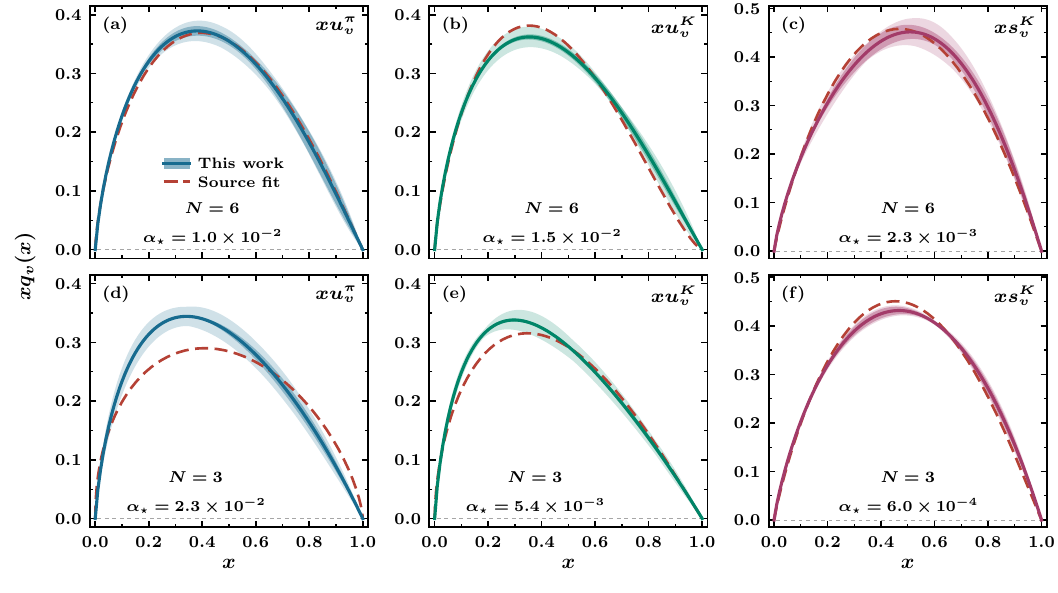}
\caption{Pion and kaon valence momentum distributions at
\(\mu=2\,\mathrm{GeV}\) in the \(\overline{\mathrm{MS}}\) scheme.
The columns show the valence distributions of the light quark in the pion
(\(xu_v^\pi\)), the light quark in the \(K^+\) (\(xu_v^K\)), and the
antistrange quark in the \(K^+\) (\(xs_v^K\)).
Panels (a)--(c) use the six nonlocal-operator moments of
Miller \emph{et al.} \cite{Miller} and (d)--(f) the three local-operator
moments of Alexandrou \emph{et al.} \cite{Alexandrou} (Table~\ref{tab:inputs}).
Solid lines show this work, dark bands the propagated moment errors
\(e_{\rm mom}\), and light bands the total uncertainty \(e\) of
Eq.~\eqref{eq:band}.
The dashed lines are the source papers' two-parameter fits.
The number of moments \(N\) and the selected regularization strength
\(\alpha_\star\) appear inside the panels.}
\label{fig:mesons}
\end{figure*}

The lattice calculations of these moments also publish PDFs, obtained by
fitting functional forms such as \(x^a(1-x)^b\) to the moments
\cite{Alexandrou2021,Alexandrou,Miller,GradientDetails}. These fits depend on
choices beyond the moments. Alexandrou \emph{et al.} found that adding a fit
parameter changed the large-\(x\) behavior inferred from the same moments
\cite{Alexandrou}. Francis \emph{et al.} showed that markedly different pion
distributions can yield similar moment ratios \cite{GradientDetails}. With
the fit form held fixed, Miller \emph{et al.} observed a shift of the peak
when they extended their fits from four to six moments \cite{Miller}. A
comparison of the published curves therefore mixes differences between the
lattice results with differences between the fits.

Reconstruction methods differ in the information they supply beyond
the moments: polynomial expansions \cite{Yndurain1978,ParisiSourlas1979},
Regge behavior or simple functional forms
\cite{Weigl1996,Detmold2001,Detmold2003}, symmetry with QCD evolution or
shape constraints for the pion \cite{Lu2024,Wang2024}, and maximum entropy,
Gaussian processes, or neural networks
\cite{MaximumEntropy,Karur,Kriesten2025,DallOlio2026}. Related inverse
problems, for PDFs from Ioffe-time or experimental data and for spectral
functions from Euclidean correlators, are treated with similar methods
\cite{BackusGilbert,Burnier2013,Karpie2019,HansenLupoTantalo,DelDebbio2021,Candido2024,Dutrieux2025,Rothkopf2026}.
Tikhonov regularization has been applied in QCD to lattice
quasi-distributions \cite{Xiong2025LaMET,Ling2026Fourier}, dispersion
relations \cite{Xiong2022Inverse,Zheng2026Inverse}, the spatial
distribution of the force on quarks \cite{Yu2026QuarkForce}, and source reconstruction in
femtoscopy~\cite{Xiong:2025bmd,Xiong:2026gps}.

In this Letter, we invert the moments with Tikhonov regularization
\cite{Tikhonov1963,EnglHankeNeubauer}. Besides vanishing endpoints, the only information added is a
smoothness condition on \(xq_v(x)\), with no global functional form, and its
strength is chosen where the curve changes least with it, by the
quasi-optimality criterion \cite{TikhonovGlasko,BauerKindermann}. We apply this to seven published sets of pion
and kaon moments at \(\mu=2\,\mathrm{GeV}\) in the modified
minimal-subtraction (\(\overline{\mathrm{MS}}\)) scheme. We compare the
curves with the fits to the same moments, and the three pion distributions
with each other and with global QCD analyses. Each curve carries an
uncertainty from the moment errors and from the regularization, which
estimates its bias, the sensitivity to the highest measured moment, and the
choice of its strength.

\emph{Reconstruction.---}
For each valence flavor, we reconstruct the momentum distribution
\begin{equation}
 \begin{aligned}
 f(x)&=xq_v(x),\\
 M_n&\equiv\int_0^1 x^{n-1}f(x)\,dx,\quad n=0,\ldots,N .
 \end{aligned}
 \label{eq:moment}
\end{equation}
Valence charge supplies the normalization \(M_0=1\), and lattice QCD the
moments \(M_1,\ldots,M_N\); the input vector is \(g=(1,M_1,\ldots,M_N)^T\).
The problem is ill-posed in the sense of Hadamard: a finite set of moments
does not fix \(f\), and a curve forced to reproduce noisy moments exactly
responds strongly to small changes in them. Regularization selects one
stable approximation, whose accuracy rests on the low moments carrying the
dominant features of the distribution.

In \(K^+=u\bar s\), \(s_v^K\) is the valence distribution of the
antistrange quark. Local operators access \(q-\bar q\) at even \(n\) and
\(q+\bar q\) at odd \(n\); as in Refs.~\cite{Alexandrou,Miller}, we treat
their connected contributions and the nonlocal moments as valence moments.

We expand \(f=\sum_j c_j\phi_j\) in continuous piecewise-linear functions
\(\phi_j\) on 101 uniformly spaced nodes, with both endpoint coefficients
zero. Analytic integration gives
\(K_{nj}=\int_0^1x^{n-1}\phi_j(x)\,dx\). The coefficients minimize
\begin{equation}
 \begin{aligned}
 \widehat c_\alpha=\underset{c}{\operatorname{arg\,min}}
 \left\{\|Kc-g\|_2^2+\alpha c^TSc\right\},\\
 c^TSc=\int_0^1[f^2+(f')^2]\,dx ,
 \end{aligned}
 \label{eq:inverse}
\end{equation}
and define the curve \(f_\alpha\).
All residual rows, including \(M_0\), have unit weight. Thus the reconstructed
charge is approximate even though its input has zero sampling error.
The regularization strength is the quasi-optimal value
\cite{TikhonovGlasko,BauerKindermann,BauerLukas}, at which the curve changes
least as \(\alpha\) varies,
\begin{equation}
 \alpha_\star=\underset{\alpha}{\operatorname{arg\,min}}\,Q(\alpha),
 \qquad Q(\alpha)=\left\|\alpha\,\frac{\partial f_\alpha}{\partial\alpha}\right\| ,
 \label{eq:qo}
\end{equation}
with \(\|\cdot\|\) the \(L^2\) norm on \([0,1]\); where \(Q\) has several
interior minima we take the one with the smallest \(Q\). It uses only the central moments.
Neither positivity nor output renormalization is imposed. The input
moments are listed in Table~\ref{tab:inputs}; we refer to them as the nonlocal, local, and
gradient-flow sets.

\begin{table*}[t]
\caption{Input moments \(M_n=\int_0^1x^nq_v(x)\,dx\) at
\(\mu=2\,\mathrm{GeV}\) in the \(\overline{\mathrm{MS}}\) scheme, with
\(M_0=1\), for the light quark in the pion (\(u_v^\pi\)), the light quark
in the \(K^+\) (\(u_v^K\)), and the antistrange quark in the \(K^+\)
(\(s_v^K\)). Errors are given in parentheses; for the nonlocal set the
statistical, fit-window, and perturbative-order errors are combined in
quadrature; the inversion uses the unrounded sums. The gradient-flow moments are the published ratios
\(M_n/M_1\) multiplied by the local-operator \(M_1\) of the pion.
Values are taken from Table~V of Ref.~\cite{Miller}, Table~III of
Ref.~\cite{Alexandrou}, and Table~III of Ref.~\cite{GradientDetails}.
The pion masses of the nonlocal, local, and gradient-flow calculations are
\(260\), \(140\), and \(411\,\mathrm{MeV}\), respectively.}
\label{tab:inputs}
{\setlength{\tabcolsep}{8pt}
\begin{tabular}{@{}c@{\hspace{10pt}}ccc@{\hspace{14pt}}ccc@{\hspace{14pt}}c@{}}\toprule
 & \multicolumn{3}{c}{Nonlocal \cite{Miller}} & \multicolumn{3}{c}{Local \cite{Alexandrou}} & Gradient flow \cite{GradientDetails}\\
\cmidrule(r{8pt}){2-4}\cmidrule(r{8pt}){5-7}\cmidrule{8-8}
\(n\) & \(u_v^\pi\) & \(u_v^K\) & \(s_v^K\) & \(u_v^\pi\) & \(u_v^K\) & \(s_v^K\) & \(u_v^\pi\)\\\midrule
\(1\) & 0.2510(54) & 0.2410(57) & 0.3080(71) & 0.2194(22) & 0.2151(12) & 0.30081(67) & 0.2194(22)\\
\(2\) & 0.1320(58) & 0.1190(47) & 0.1650(73) & 0.1021(34) & 0.0925(11) & 0.14312(86) & 0.0950(32)\\
\(3\) & 0.0630(99) & 0.0570(63) & 0.094(10) & 0.079(25) & 0.0557(54) & 0.0881(41) & 0.0603(51)\\
\(4\) & 0.039(17) & 0.026(17) & 0.0710(67) &  &  &  & 0.0285(94)\\
\(5\) & 0.016(16) & 0.0140(71) & 0.030(12) &  &  &  & 0.0347(86)\\
\(6\) & 0.007(39) & 0.004(20) & 0.0280(77) &  &  &  & \\
\bottomrule\end{tabular}
}
\end{table*}

\emph{Uncertainty analysis.---}
Let \(R_\alpha\) denote the regularized inverse, \(f_\alpha=R_\alpha g\).
For moments \(g\) within a distance \(\delta\) of the exact moments \(Kf\) of the true
distribution \(f\),
\begin{equation}
 \|f_\alpha-f\|\leq\delta\,\|R_\alpha\|+\|R_\alpha Kf-f\| .
 \label{eq:bound}
\end{equation}
The first term is the amplified input error. The second is the
approximation error from replacing the inverse of \(K\) by \(R_\alpha\)
with finitely many moments; it appears as a systematic bias of the
reconstruction and cannot be evaluated without knowing \(f\). We estimate
the uncertainty with four contributions around the central curve
\(f_{\alpha_\star}\). (i) At fixed \(\alpha_\star\) the inverse is linear in
\(g\), so the quoted moment errors \(\sigma_n\) propagate as
\(e_{\rm mom}^2(x)=\sum_{n=1}^N[\partial f_{\alpha_\star}(x)/\partial
M_n]^2\sigma_n^2\).
For the nonlocal set, the input errors
combine its three quoted components in quadrature; they include more than
statistical fluctuations. (ii) For the approximation error we substitute the reconstruction
for the unknown \(f\): the moments of
\(f_{\alpha_\star}\), with \(M_0\) reset to one, are inverted again at the
same \(\alpha_\star\), giving \(\widetilde f\) and the re-inversion error
\(e_{\rm reinv}=|f_{\alpha_\star}-\widetilde f|\).
(iii) The moment set is truncated at order \(N\). Removing the highest moment and selecting the
quasi-optimal strength \(\alpha_\star^{(N-1)}\) of the remaining moments gives \(f^{(N-1)}\) and
\(e_{\rm trunc}=|f_{\alpha_\star}-f^{(N-1)}|\). This
truncation error measures the sensitivity of the curve to the order at
which the moment set ends.
(iv) Both terms of Eq.~\eqref{eq:bound} depend on \(\alpha\), and the
quasi-optimality criterion fixes one value out of a range of acceptable ones.
Regularized unfolding of collider data meets the same
question and varies the regularization parameter \(\tau\) by a factor
of two in each direction \cite{H1Groomed}. Since \(\alpha\) corresponds to
\(\tau^2\) \cite{TUnfold}, we take
\begin{equation}
 e_\alpha(x)=\max_{\alpha_\star/4\,\leq\,\alpha\,\leq\,4\alpha_\star}
 \left|f_\alpha(x)-f_{\alpha_\star}(x)\right| .
 \label{eq:ealpha}
\end{equation}
We display
\begin{equation}
 f_{\alpha_\star}\pm e,\quad
 e^2=e_{\rm mom}^2+e_{\rm reinv}^2+e_{\rm trunc}^2+e_\alpha^2 .
 \label{eq:band}
\end{equation}
The same four steps applied to an integral of the curve give its
uncertainty. The band is conditional on the smoothness penalty and on the range of
Eq.~\eqref{eq:ealpha}.

\emph{Meson distributions.---}
Figure~\ref{fig:mesons} shows the reconstructions from the nonlocal
(a)--(c) and local (d)--(f) sets. All six panels
use the same grid, penalty, and rule for the regularization strength; only
the input moments and their errors differ. The selected strength
\(\alpha_\star\) ranges from \(6.0\times10^{-4}\) for the local antistrange
quark to \(2.3\times10^{-2}\) for the local pion; the moment errors enter
only through the band. The total band is wider than the moment-error band
by factors of \(1.5\) to \(2.3\) in norm among the nonlocal panels and
\(1.4\) to \(4.8\) among the local ones. In the kaon, the reconstructed \(\langle x\rangle\) of the antistrange and light quarks
are \(0.309(11)\) and \(0.242(8)\) for the nonlocal set, against inputs of
\(0.308\) and \(0.241\), and \(0.299(3)\) and \(0.223(7)\) for the local
set, against \(0.301\) and \(0.215\); the errors are the total
uncertainties. For the nonlocal and local sets, respectively, the antistrange distribution
peaks at \(x\simeq0.51\) and \(0.47\), and the light one at \(0.35\) and
\(0.30\).
These four positions move by at most \(0.03\) under re-inversion,
truncation, and the variation of \(\alpha\).
The pion peaks at \(x\simeq0.38\)
for the nonlocal set and \(x\simeq0.34\) for the local set.

The dashed curves are the source papers' fits \(q_v\propto x^a(1-x)^b\)
to the same moments. They lie inside our total band at \(27\)--\(88\%\) of the points in
\(0.05\leq x\leq0.95\), and in five panels they agree with our curves on
the peak height to within \(0.03\). The local pion differs most: its fit
peaks lower by \(0.05\), at \(x\simeq0.41\) against \(0.34\) for our curve. This
fit alone rises faster than \(x^{1/2}\) at small \(x\), as \(x^{0.47}\),
which makes our penalty \(\int_0^1(f')^2\,dx\) very large; our curve cannot
follow it and lies above the fit for \(0.08\lesssim x\lesssim0.55\). Two descriptions of the same
input moments can therefore still differ by more than the band.

The quasi-optimal strength, Eq.~\eqref{eq:qo}, does not refer to the
moment errors, so the residuals \(r_n=M_n^{\rm rec}-M_n\) are not tied to
them: \((\sum_{n=0}^N r_n^2)^{1/2}\), with \(r_0=M_0^{\rm rec}-1\), lies
between \(0.60\) and \(2.1\) times \(\delta=(\sum_{n=1}^N\sigma_n^2)^{1/2}\),
and individual moments can lie several errors from their inputs. In each
set, the largest miss occurs for the pion. In the local set, the
reconstructed \(M_1\) lies \(7.1\sigma_1\) above its input and the
reconstructed charge \(M_0\) is \(0.973\). In the nonlocal set, \(M_2\) lies
\(3.2\sigma_2\) below its input.

\begin{figure}[t]
\includegraphics[width=\columnwidth]{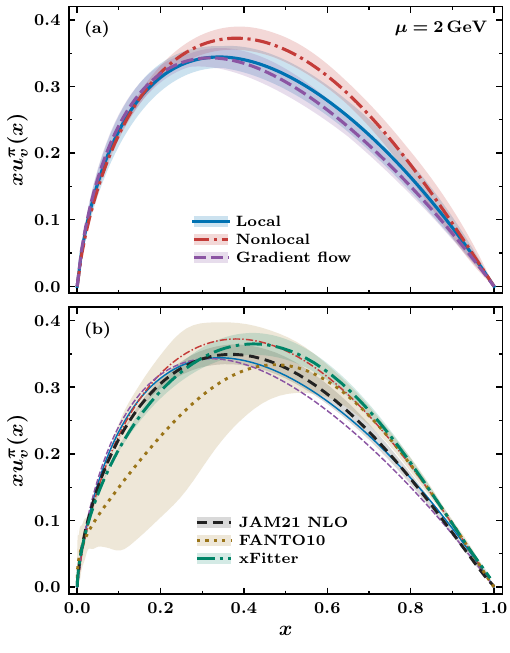}
\caption{Valence distribution of the light quark in the pion
(\(xu_v^\pi\)) at \(\mu=2\,\mathrm{GeV}\) in the \(\overline{\mathrm{MS}}\) scheme, from
(a) the three lattice inputs of Table~\ref{tab:inputs} and (b) three global
fits; panel (b) repeats the central lattice curves as thin lines with the
colors and line styles of panel (a).
Reconstruction bands in (a) show the total uncertainty of Eq.~\eqref{eq:band};
JAM21, FANTO10, and xFitter
bands follow their respective prescriptions \cite{JAM,FANTO,XFitter}.}
\label{fig:comparison}
\end{figure}

\emph{A common-scale pion comparison.---}
Figure~\ref{fig:comparison} compares the three lattice inputs with JAM21
NLO, FANTO10, and xFitter \cite{JAM,FANTO,XFitter}.
In Fig.~\ref{fig:comparison}(a), the lattice inputs differ by more than
their quoted errors. With
the moment errors alone, the curves would differ by up to \(4.4\)
combined half-widths \(\sqrt{e_1^2+e_2^2}\), where \(e_1\) and \(e_2\) are
the half-widths of the two curves, for the local and nonlocal pair, \(6.7\) for the nonlocal and gradient-flow pair, and \(3.4\) for the
local and gradient-flow pair. With the full uncertainty, the local and
gradient-flow curves agree at every \(x\), and the local and nonlocal
curves at \(57\%\) of the points in \(0.05\leq x\leq0.95\). The nonlocal
and gradient-flow curves, the most different pair, agree at \(40\%\) of
the points and differ by at most \(2.2\) combined half-widths; the nonlocal
curve lies higher for \(0.3\lesssim x\lesssim0.8\). Part of this agreement comes from the
regularization, which brings the reconstructed \(\langle x\rangle\) of the
local, nonlocal, and gradient-flow curves, \(0.235(13)\), \(0.253(10)\), and
\(0.230(7)\), respectively, closer together than the inputs, \(0.2194(22)\), \(0.2510(54)\), and \(0.2194(22)\). A difference
between lattice calculations that is clear in their moments is therefore
only partly resolved in \(x\).

Figure~\ref{fig:comparison}(b) shows that the full uncertainty does not
make every curve agree. The local curve lies within the combined
half-width of JAM21 at every \(x\) and of FANTO10 over \(86\%\) of
\(0.05\leq x\leq0.95\). The nonlocal curve lies within that of FANTO10 at
every \(x\) but above JAM21 for \(0.12\lesssim x\lesssim0.77\). The gradient-flow curve, computed at the
heaviest pion mass, agrees least: it rises more steeply at small \(x\) and
lies lower at intermediate \(x\). At \(x=0.6\), JAM21, FANTO10, and
xFitter give \(0.290(15)\), \(0.309(24)\), and \(0.323(13)\), compared with
\(0.279(23)\), \(0.316(18)\), and \(0.265(17)\) for the local, nonlocal,
and gradient-flow curves, respectively.

\emph{Uncertainty budget.---}
We summarize each contribution by the norm
\(\|e_i\|=(\int_0^1e_i^2\,dx)^{1/2}\). For four of the seven inputs of
Figs.~\ref{fig:mesons} and \ref{fig:comparison}, the \(\alpha\) term is the
largest of the four; it supplies \(15\)--\(73\%\) of \(\|e\|^2\). The moment
error is the largest for the nonlocal pion and the local antistrange quark,
and the truncation term for the local pion. The total exceeds the propagated
moment error by factors of \(1.4\) to \(4.8\). The size of the \(\alpha\) term follows from the range in
Eq.~\eqref{eq:ealpha}. With the factor halved,
\(\alpha_\star/2\leq\alpha\leq2\alpha_\star\), the \(\alpha\) term is the
largest for none of the inputs, and the total exceeds the moment error
by factors of \(1.2\) to \(3.2\).

The truncation term is small for the nonlocal set, whose highest moments
carry the largest errors and therefore add little. Inverting this set with
its first \(N=3,\ldots,6\) moments, each with its own \(\alpha_\star\),
gives curves within the combined bands of the six-moment curves at every
\(x\) for the pion and the light quark, and at \(88\%\) or more of the points
for the antistrange quark.

\emph{Tests with published fits.---}
To test the total band, we invert moments of published fits whose \(x\)
dependence is known: the source fits of Fig.~\ref{fig:mesons} and, for the
pion, the central JAM21 and xFitter curves of Fig.~\ref{fig:comparison}.
For each lattice input we compute the moments of these fits up to the same
order, add Gaussian noise with the input errors, and repeat the full
procedure, \(\alpha_\star\) and \(\alpha_\star^{(N-1)}\) included, for 400 noisy
copies. This gives 20
tests, one for each pairing of an input with a fit of the same flavor. We
leave out the \(9\%\) of copies for which \(Q\) has no interior minimum,
mostly for the local antistrange quark.

The moment-error band contains the original fit at \(37\%\) of the points
on average, and the total band at \(61\%\), a shortfall also known
from the unfolding of collider spectra \cite{KuuselaPanaretos}. The result
depends on the shape of the original fit: the local-pion fit, which rises as
\(x^{0.47}\), is recovered at only \(23\)--\(30\%\) of the points for every
pion input, against \(39\)--\(85\%\) for the other pion distributions. A distribution that is less smooth than the penalty prefers can
therefore agree with the same moments and lie outside the band.

\emph{Conclusion.---}
We have reconstructed pion and kaon valence momentum distributions from
lattice Mellin moments with one Tikhonov inverse, using the same settings
and the same rule for the regularization strength for every input. The
uncertainty combines the moment errors with the re-inversion, truncation,
and \(\alpha\) terms. Together, the last three exceed the moment errors
for every input, and the total uncertainty exceeds the moment errors alone by
factors of \(1.4\) to \(4.8\). The three pion inputs differ in their
moments by more than their quoted errors, yet their reconstructed
distributions differ by at most \(2.2\) combined uncertainties for
\(0.05\leq x\leq0.95\).

The tests with published fits show that the moment errors alone are not
enough: the resulting band contains the original fit at only about a
third of the points. Adding the other three terms raises this to about
three fifths. The largest misses occur where the original fit is less
smooth than the penalty prefers, a shape that a few moments cannot rule
out. For the same reason, the present moments, in number and precision, do
not determine the power with which the distribution vanishes at \(x=1\)
\cite{Mimicry}. A reconstructed distribution should therefore be published
together with how well it reproduces each input moment and the size of
each uncertainty term. As further moments are published, the same
procedure can show how much each new moment changes the curve and its
band.

\section*{Acknowledgments}
We are very grateful to Hsiang-nan Li, Yan-Qing Ma, Wei Wang, Xu Feng, and
Jian Liang for many fruitful discussions.
This work is supported by the National Natural Science Foundation of China
under Grant Nos.~12335003 and 12571455, by the Scientific Research
Innovation Capability Support Project for Young Faculty under Grant
No.~ZYGXQNJSKYCXNLZCXM-P2, and by the Fundamental Research Funds for the
Central Universities under Grant Nos.~lzujbky-2023-stlt01,
lzujbky-2024-oy02, and lzujbky-2025-eyt01. J.X. is supported in part by the
Key Laboratory for Particle Astrophysics and Cosmology, Ministry of
Education.

\bibliography{references}

\end{document}